\documentclass[11pt,a4paper]{article}

\usepackage[T1]{fontenc}
\usepackage[utf8]{inputenc} 
\usepackage{graphicx}
\usepackage{amsmath,amssymb}
\usepackage{cite}
\usepackage[colorlinks=true,linkcolor=blue,citecolor=blue,urlcolor=blue]{hyperref}
\usepackage{orcidlink}
\usepackage{QCDEX2026}

\begin{document}

\noindent\includegraphics[width=0.4\textwidth]{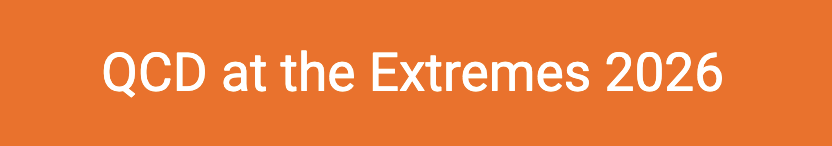}\par
\vspace{0.6em}
\begin{center}
  {\LARGE\bfseries Krylov complexity in hairy AdS soliton: A possible probe to soliton/black brane transition\par}
  \vspace{0.8em}
  {\large
    Adrita Chakraborty$^{1,*}$\orcidlink{},
    \quad Balbeer Singh$^{2}$\orcidlink{},\quad Sanjay Pant$^{3}$\orcidlink{},\quad Aritra Banerjee$^{4}$\orcidlink{}\par}
  \vspace{0.5em}
  {\small
    $^{1}$Faculty of Physics and Applied Computer Science, \\AGH University of Krakow, al. A. Mickiewicza 30, 30-059 Krakow, Poland\par
    $^{2}$Department of Physics, Indian Institute of Technology Kharagpur, Kharagpur - 721302, India\par
    $^{3}$Department of Physics, School of Physical Sciences, DIT University,\\Mussoorie-Diversion Road, Makkawala, Dehradun, Uttarakhand -248009, India\par
       $^{4}$Birla Institute of Technology and Science, Pilani Campus, Pilani, Rajasthan 333031, India, and Asia Pacific Center for Theoretical Physics, Postech, Pohang 37673, Korea.}\\
  \vspace{0.35em}
  {\small $^{*}$Corresponding author: \href{mailto:adimantapanch95@gmail.com}{adimantapanch95@gmail.com}\par}
  \vspace{0.35em}
  {\small\itshape refereed by the conveners of QCDEX2026\par}
\end{center}
\vspace{0.5em}

\begin{abstract}
We investigate the temporal growth of Krylov complexity of the thermal spectral measures associated to the dual boundary theory of a 5D analytical AdS soliton solution of Einstein-Dilaton gravity action. The chosen solitonic background assumes a scalar hair due to a nontrivial dilatonic potential present in the gravity action. We implement the usual Lanczos algorithm on the thermally symmetric discrete spectral measures of the chosen soliton geometry and obtain oscillatory bounded growth of Krylov complexity with time. Further, we derive the Krylov complexity growth of the continuous spectral density for the cousin black brane saddle in our theory. Finally, we suggest some possibility of attaining the saddle exchange from soliton to black brane  by using Krylov complexity in the same parametric space.
\end{abstract}

\noindent\textbf{Keywords:} Krylov complexity, hairy AdS solitons, black branes, spectral functions, soliton–black-brane transition.

\section{Introduction}
Complexity is robust in most of the physical systems existing in the real world. Complex systems are composed of many interacting degrees of freedom whose collective behavior cannot be understood simply by analyzing its constituents independently. In such systems, collective behaviour of large number of constituents is considerably different than the dynamics of individual element. Any small change in the initial conditions of these systems causes unexpectedly large and irreversible changes in the system. Rigorous algorithm is required to analyse such complex dynamics. Examples of complex systems cover a vast realm ranging from natural ecosystems, financial markets to many body physics. Complexity quantifies how complicated the dynamics of a system becomes as it evolves. \\

In the context of gauge/gravity holography\cite{Maldacena:1997re}, operator growth has emerged over the last few years as an informative
probe of quantum dynamics \cite{Nandy:2024htc,Rabinovici:2025otw}. A
simple operator, evolved in time, spreads over an ever larger portion of
operator space, and its evolution carries information
about the underlying Hamiltonian. Krylov complexity \cite{Parker:2018yvk}
serves as one of the well-explored candidate for measuring the complexity of the operator evolution under a quantised interaction Hamiltonian. The generating Hamiltonian is repeatedly applied on the operator via a Liouvillian. For nth iterative application of the Liouvillian, the well-known Lanczos algorithm constructs  an orthonormal basis of the evolved operators with tridiagonal matrix elements represented by the Lanczos coefficients. Finally, the mean position of the operator along the iterated semi-infinite chain
 defines its Krylov complexity
\cite{Barbon:2019wsy,Rabinovici:2020ryf,Caputa:2021sib,Avdoshkin:2022xuw}.
Chaotic many-body systems exhibit linear growth of the Lanczos and hence the complexity grows exponentially at a rate that bounds
the Lyapunov exponent \cite{Parker:2018yvk,Avdoshkin:2019trj,Dymarsky:2019elm}.
Since then, operator growth has been studied in a wide range of settings,
including integrable and chaotic spin chains
\cite{Rabinovici:2022beu,Malik:2025vec}, the SYK model and JT gravity
\cite{Jian:2020qpp}, two-dimensional conformal field theories
\cite{Caputa:2021ori,Kundu:2023hbk}, free and interacting quantum field
theories \cite{Dymarsky:2021bjq,Avdoshkin:2022xuw,Camargo:2022rnt}, and
holography \cite{Ambrosini:2025hvo,Aguilar-Gutierrez:2025hol}, where
emergent symmetries \cite{Magan:2020iac} and saddle-dominated scrambling
\cite{Bhattacharjee:2022vlt} have been identified as sources of
exponential growth without chaos.

In holography
\cite{Maldacena:1997re,Gubser:1998bc,Witten:1998qj}, a large-$N$ gauge
theory on a spatial circle at finite temperature admits two competing gravitational saddles \cite{Hawking:1982dh,Witten:1998zw}:
an AdS soliton \cite{Horowitz:1998ha}, whose compact spatial circle shrinks
smoothly in the interior, and a black brane, whose thermal circle shrinks
at a horizon. The dominance of any of the saddles and an eventual critical confinement-deconfinement phase transition \cite{Svetitsky:1982gs,Witten:1998zw,Aharony:2003sx} depend on their free energies. At high temperature, the black brane dominates and describes the deconfined phase. The
soliton dominates at low temperature, describing the confined phase. The corresponding
exchange of the saddles occurs where the two free energies cross. 
Normal modes of the soliton bulk field assumes the discrete``glueballs'' spectrum of the dual theory
\cite{COOT,ConstableMyers,BMT} whereas on the brane, the absorption by the horizon causes continuous
spectrum. 
The spectral measure of a boundary operator
switches from a continuum in black brane to a discrete comb in soliton at the exchange. One can expect the Krylov complexity to be
sensitive to such structural change in the spectra of these two saddles. Recently Krylov complexity has been found as an order parameter for confinement at large $N$
\cite{Anegawa:2024wov}. Furthermore, signatures of confinement in Krylov dynamics
have also been studied both holographically \cite{Fatemiabhari:2026goj}
and in lattice models \cite{Jiang:2025kcc}. Although the phenomena of the saddle
exchange is not directly governed by the Krylov data, the measure of
Krylov complexity provides a diagnostic of the dominant saddle, a
horizon or a smooth cap, from the data fed by the spectral measure relevant to the geometry. 

In this work we examine this proposal in a family of five-dimensional
Einstein--scalar theories, constructed by Anabal\'on, Astefanesei and
Choque(AAC)\cite{Acena:2012mr,Anabalon:2016izw}, that admit exact
hairy black branes and hairy AdS solitons. Such solutions are labelled by a
hair coupling $a$ and the two saddles. First, the two saddles of each theory
are related by the
exchange of the thermal and spatial circles. The crossover of the free energies of these saddles occurs exactly at $\beta=L_\theta$ for every value of $a$. Further, the hair
introduces continuous structural changes in the geometry and the spectrum  over many orders of
magnitude in $|a|$. These features make these AAC soliton solutions a potential laboratory to test the sensitivity of the Krylov data in understanding the physics of the saddle exchange\footnote{Chaos and
scrambling in the same hairy soliton were studied in
\cite{Chakraborty:2025crb}, and the relation between confining backgrounds
and chaos more generally in \cite{Basu:2013uva}.}.
Here we aim to analyze a restricted
hairy-saddle exchange by using the saddle-resolved Krylov observables.

We summarise our primary observations as follows. We solve both spectral problems concerning soliton and brane  numerically with substantial analytic control. On the soliton, the discrete
tensor glueball spectrum and its residues are obtained via independent shooting method applied on a Sturm–Liouville-like eigenvalue problem. On the black brane, analytical WKB followed by numerics yields
the continuous spectral density from an exact radial flux identity under infalling boundary conditions.  On the brane, the Lanczos coefficients approach
linear dependency on the maximum number of iterations, and the complexity grows exponentially over the resolved
interval. On the soliton, the alternating Lanczos
coefficients develop bounded and quasi-periodic Krylov complexity over time. At the restricted hairy-saddle exchange, selecting
the lower-free-energy member of the hairy pair
produces a discontinuity in the finite-time Krylov
diagnostic. 

The paper is organised as follows. Section~\ref{sec2} reviews the
Einstein--scalar theory and its exact hairy black branes and solitons. In
Sec.~\ref{sec3}, we discuss 
the Lanczos algorithm used to measure the growth of Krylov complexity along with the discrete and continuous spectral measures corresponding to the hairy soliton and black brane geometries under consideration. We present in section~\ref{sec4}, our observations of oscillatory bounded Krylov complexity of soliton and its exponential increase for black brane. Added to this, we show the ability of Krylov complexity to catch the exchange between hairy soliton and hairy black brane saddles. We summarise our research in sec~\ref{sec5}.

\section{Hairy AdS black brane and soliton geometries}
\label{sec2}
In this section we briefly  review the geometry of hairy AdS soliton solutions in Einstein-dilaton gravity theory. These solutions are engineered by incorporating double analytic continuation along time and one of the spatial directions in a planar AdS black brane. Such solutions are regular and asymptotically merge to planar AdS spacetime. Hairy AdS solitons are such cousins of AdS black brane geometries with finite scalar hair. Anabalón, Astefanesei and Choque(AAC) family of analytic 5D metric for hairy black brane geometry can be considered as \cite{Anabalon:2016izw} 
\begin{subequations}
\begin{align}
    &ds^2 = \Omega(x)\left[-f(x)dt^2+\frac{\eta^2 dx^2}{f(x)}+\frac{dx_1^2}{l^2}+\frac{dx_2^2}{l^2}+\frac{dx_3^2}{l^2}\right]\\&
    \Omega(x) = \frac{25 x^4}{\eta^2(x^5-1)^2},~~F(x;a)\equiv l^2f(x)
=
1+\frac{a}{90000}P(x),
    \end{align}
    \label{hairy black hole 5d}
\end{subequations}where $a=\alpha l^2$ is the dimensionless hair parameter and
\begin{equation}
P(x)
=
x^{10}-6x^5+30\ln x+3+\frac{2}{x^5}.
\label{eq:P}
\end{equation}The conformal boundary of the above geometry is at $x=1$. 
 This is a legitimate solution of the Einstein–dilaton gravity action 
\begin{equation}
    I=\int_{\mathcal{M}}d^5x\sqrt{-g}\left[R-\frac{1}{2}\partial_{\mu}\phi\partial^{\mu}\phi-V(\phi)\right]-\frac{1}{\kappa}\int_{\partial\mathcal{M}}d^4x\sqrt{-\gamma}K\,,
    \label{bulk action}
\end{equation}where, $V(\phi)$ is a scalar potential that induces the appearance of hair in the corresponding background solution and $\kappa=8\pi G_N$. $K$ defines the extrinsic curvature of the boundary of the manifold $\mathcal{M}$ and $\gamma$ is the determinant of the induced metric on the boundary. The explicit functional form of the potential $V(\phi)$ is given in \cite{Acena:2012mr,Anabalon:2016izw} which contains the intrinsic hairy parameter $a$. For $x>0$, the stability of the solution (\ref{hairy black hole 5d}) demands only negative values of $\alpha$, in other words, $a$. We particularly choose the conformal factor $\Omega(x)$ and $f(x)$ for the metric as what was considered in \cite{Anabalon:2016izw} for $\nu=5$. The exact form of the conformal factor helps designating a scalar potential that has a logarithmic dependence on the radial coordinate in the bulk gravity theory. The geometry of hairy AdS soliton is obtained by applying the double Wick rotation such as $t\rightarrow i\theta$ and $x_1\rightarrow i\tau$ so that it reduces to \cite{Horowitz:1998ha} 
\begin{equation}
    ds^2 = \Omega(x)\left[-\frac{d\tau^2}{l^2}+\frac{\lambda^2 dx^2}{f(x)}+f(x) d\theta^2+\frac{dx_2^2}{l^2}+\frac{dx_3^2}{l^2}\right], 
    \label{hairy AdS soliton 5d}
\end{equation}
where the integration constant is designated as $\lambda$ to make it different from $\eta$ of the hairy AdS black brane. The conformal factor $\Omega(x)$ takes the form of


\begin{equation}
    \Omega(x)
=
\frac{25x^4}{\lambda^2(x^5-1)^2}
    \label{conf factor for hairy soliton}
\end{equation}Nevertheless, the blackening factor $f(x)$ remains the same as it is fully a function of the radial scale $x$ of the hairy AdS black brane geometry, and there is no Wick rotation applied along the radial direction. The cigar-like geometry of such soliton is horizonless and regular at $x=x_s$ along the radial scale, where
\begin{equation}
    F(x;a)|_{x=x_s}=0
\end{equation}At the same point on the radial scale, the hairy black brane perceives its horizon. Due to regularity, the resulting bulk geometry for the hairy soliton extends as, $1<x\leq x_s$. The cigar-like structure introduces an emergent IR cutoff and hence a dynamical energy scale in the corresponding theory \cite{Witten:1998zw}. The topology of the boundaries of both of these saddles are exactly same. 
 Solitonic geometries find their own significance in studying confining properties in the dual boundary field theory as there appears discrete mass gap in the infrared regime due to its regular cigar-like construction. On the other hand, black brane admits continuous spectrum which is a signature of deconfinement. The free-energy difference between the two saddles is
\begin{equation}
\Delta F
\equiv
F_{\mathrm{BH}}-F_{\mathrm{sol}}
=
c(a)V_\perp
\left(
\frac1{L_\theta^3}-\frac{L_\theta}{\beta^4}
\right)\,,
\label{eq:DeltaF}
\end{equation}where, $L_{\theta}$ is the radius of compactification along the $\theta$ direction in the soliton background.
Thus, the two branches cross at
\begin{equation}
\beta_c=L_\theta.
\label{eq:critical}
\end{equation}
For $\beta<L_\theta$, the black brane has lower free energy,
whereas the soliton is favoured for $\beta>L_\theta$.
The crossing is independent of $a$ because both saddles
share the same coefficient $c(a)$ and are only related by
exchange of the boundary circles. In the following sections, we will explore the growth of Krylov complexity of the discrete and continuous spectral measures of our chosen soliton and its cousin black brane backgrounds.
\section{ Krylov complexity for operators }
\label{sec3}
Krylov complexity characterizes the complex spread of
an operator under iterative action of the Liouvillian \cite{Parker:2018yvk, Avdoshkin:2022xuw, Rabinovici:2025otw}. The construction of the Liouvillian is determined by the thermal spectral
measure of the operator's two-point function. Let us introduce the machinery of the operator growth in this section. 
\subsection{Lanczos algorithm}
\label{sec:krylov}

 In this part, we will discuss the Lanczos algorithm which efficiently measures the growth of Krylov complexity. For a Hermitian operator $\mathcal O$, we define
$\mathcal L=[H,\cdot]$, so that
$\mathcal O(t)=e^{i\mathcal Lt}\mathcal O$.
The thermally symmetric inner product is
\begin{equation}
(A|B)
=
\operatorname{Tr}
\left(
\rho^{1/2}A^\dagger\rho^{1/2}B
\right),
\qquad
\rho=\frac{e^{-\beta H}}{Z}.
\label{eq:inner-product}
\end{equation}
We normalise the initial operator as
$|\mathcal O_0)
=|\mathcal O)/\sqrt{(\mathcal O|\mathcal O)}$.
Its autocorrelation function is
\begin{equation}
G(t)
=
(\mathcal O_0|\mathcal O_0(t))
=
\int_{\mathbb R}
e^{-i\omega t}\,d\widehat\mu(\omega),
\label{eq:autocorrelation}
\end{equation}
where $d\widehat\mu$ is a positive, normalised
spectral measure. 
The Lanczos algorithm \cite{Lanczos:1950zz,ViswanathMuller} constructs an orthonormal
basis $\{|\mathcal O_n)\}$ which represents the Liouvillian as a tridiagonal matrix:
\begin{equation}
\mathcal L|\mathcal O_n)
=
b_{n+1}|\mathcal O_{n+1})
+
b_n|\mathcal O_{n-1}),
\qquad
b_0=0.
\label{eq:lanczos}
\end{equation}
The diagonal coefficients vanish because the measure
is even for a Hermitian operator. The $b_n$ are equivalently the recurrence
coefficients of the monic orthogonal polynomials \cite{ViswanathMuller,Gautschi,Muck:2022xfc}
associated with $d\widehat\mu$,
\begin{equation}
P_{n+1}(\omega)
=
\omega P_n(\omega)
-b_n^2P_{n-1}(\omega),
\qquad
b_n^2=\frac{h_n}{h_{n-1}},
\qquad
P_{-1}=0,\quad P_0=1,
\label{eq:recursion}
\end{equation}
where
$h_n=\int P_n(\omega)^2d\widehat\mu(\omega)$. Such recursion relation can be identified with the discrete Schrödinger equation on the Krylov chain, rewritten in the spectral variable $\omega$.
Expanding the time-evolved seed operator as
\begin{equation}
|\mathcal O_0(t))
=
\sum_{n=0}^{\infty}
i^n\phi_n(t)|\mathcal O_n),
\end{equation}
we obtain
\begin{equation}
\dot\phi_n
=
b_n\phi_{n-1}
-b_{n+1}\phi_{n+1},
\qquad
\phi_n(0)=\delta_{n0}.
\label{eq:hopping}
\end{equation}
The Krylov complexity is represented by the mean position along
the resulting semi-infinite chain,
\begin{equation}
K(t)
=
\sum_{n=0}^{\infty}
n|\phi_n(t)|^2.
\label{eq:K}
\end{equation}
At early times,
\begin{equation}
K(t)
=
b_1^2t^2+O(t^4),
\qquad
b_1^2
=
\int_{\mathbb R}
\omega^2d\widehat\mu(\omega).
\label{eq:early-K}
\end{equation}
The initial quadratic growth is characterized
by the second moment of the spectral measure $\hat{\mu}(\omega)$.
The subsequent evolution depends on the full sequence
of Lanczos coefficients and hence on the distribution
of spectral weight over frequency.

We are interested here to examine the fate of the Krylov complexity growth with the change from a discrete measure for soliton to a continuous one for black brane. 
\subsection{Spectral measures in hairy soliton and black brane}
 In this section, we discuss the explicit functional forms of the discrete and continuous spectral measures associated to 5D hairy AdS soliton under consideration and its cousin black brane respectively.

\subsection*{Discrete spectral measures}
\label{sec:discrete}
A minimally coupled bulk field of mass $m$ obeys $(\Box-m^2)\Psi=0$.
A general soliton fluctuation
has the Fourier decomposition
\begin{equation}
\Psi(\tau,x,\theta,\vec{x}_\perp)
=
e^{-i\omega\tau}
e^{ik_\theta\theta}
e^{i\vec{k}_\perp\cdot\vec{x}_\perp}
\psi(x),
\qquad
k_\theta=\frac{2\pi n}{L_\theta},
\quad n\in\mathbb Z.
\label{eq:general-Fourier}
\end{equation}
We will set $n=0$ and $\vec{k}_\perp=0$ for the rest of our study,
so that $\Psi=e^{-i\omega\tau}\psi(x)$ on the soliton.
The corresponding black-brane perturbation assumes a form
$\Psi=e^{-i\omega t}\psi(x)$ with vanishing spatial
momentum. 
For the soliton metric in \eqref{hairy AdS soliton 5d}, the equation of motion reduces to
\begin{equation}
\frac{1}{\widetilde\Omega^{5/2}}
\left(
\widetilde\Omega^{3/2}F\psi'
\right)'
+
\left(
\frac{M^2}{\widetilde\Omega}
-l^2m^2
\right)\psi
=0,
\qquad
M=\lambda l^2\omega.
\label{eq:soliton-radial}
\end{equation}
Equivalently,
\begin{equation}
-(p\psi')'+q\psi=M^2w\psi,
\label{eq:soliton-SL}
\end{equation}
with
\begin{equation}
p=\widetilde\Omega^{3/2}F,
\qquad
q=l^2m^2\widetilde\Omega^{5/2},
\qquad
w=\widetilde\Omega^{3/2}.
\label{eq:SL-coefficients}
\end{equation}
The coefficients depend on the hair coupling $a$ but not
on $\lambda$. The dimensionless eigenvalues $M_n$ are
therefore functions of $a$ and of the chosen fluctuation
channel, while the physical frequencies scale as
$\omega_n=M_n/(\lambda l^2)$. The above spectral problem is often that of a self-adjoint Sturm–Liouville operator on a finite interval.
Matching the near-boundary and near-tip solutions determine the
leading quantisation condition
\begin{equation}
    M_nR
=
\pi\left(n+\frac{\nu}{2}+\frac12\right)
+O(n^{-1}),
\qquad n=0,1,2,\ldots,
\end{equation}in the large frequency approximation.
In a horizonless confining geometry, like the soliton, this quantisation condition yields discrete masses of the isolated normal modes.  The corresponding
spectral measure is the sum over real poles at the normal-mode frequencies 
\begin{equation}
d\mu(\omega)
=
\sum_nw_n
\left[
\delta(\omega-\omega_n)
+\delta(\omega+\omega_n)
\right]d\omega,
\label{eq:comb}
\end{equation}
with positive weights $w_n$ due to self-adjointness of the operator. 



For a discrete normal-mode spectrum, the retarded
Green's function admits the representation
\begin{equation}
G_R(\omega)
=
\sum_n
\frac{Z_n}
{(\omega+i0)^2-\omega_n^2}
+\text{contact terms},
\label{eq:GR-poles}
\end{equation}
The corresponding spectral density $\rho_{\text{spec}}(\omega)$ is expressed in terms of the imaginary part of $G_R(\omega)$ and for soliton, it also acquires discrete poles as $\rho_{\mathrm{spec}}(\omega)=\sum_n\frac{\pi Z_n}{2\omega_n}\big[\delta(\omega-\omega_n)-\delta(\omega+\omega_n)\big]$.
The thermally symmetric measure is therefore a discrete comb
\begin{equation}
G_{12}(\omega)
=
\sum_n
\frac{\pi Z_n}
{2\omega_n\sinh(\beta\omega_n/2)}
\left[
\delta(\omega-\omega_n)
+\delta(\omega+\omega_n)
\right].
\label{eq:discrete-measure}
\end{equation}

Both the frequencies $\omega_n$ and residues $Z_n$
enter the Lanczos construction, where this is fed in as a finite list of nodes at $\pm \omega_n$. 
\subsection*{Continuous spectral measures}
\label{sec:continuous}
For the black brane, the  radial equation takes the form as
\begin{equation}
\frac{1}{\widetilde\Omega^{5/2}}
\left(
\widetilde\Omega^{3/2}F\psi'
\right)'
+
\left(
\frac{\widehat\omega^2}{\widetilde\Omega F}
-l^2m^2
\right)\psi
=0,
\qquad
\widehat\omega=\eta l^2\omega.
\label{eq:brane-radial}
\end{equation}
Although, the radial derivative operator is identical to that of
the soliton they are different in the frequency term that contains an extra factor of $F^{-1}$ on the brane. Unlike soliton, the black brane acquires a horizon at the point where, $F(x)=0$. Due to the absence of regularity at the horizon, two local solutions of the radial equation behave as 
\begin{equation}
\psi(x)
\sim
(x_h-x)^{\pm i\widehat\omega/q_h},
\qquad q_h=|F'(x_h)|.
\label{eq:brane-horizon-branches}
\end{equation}
The retarded
prescription \cite{Son:2002sd} selects the infalling branch
\begin{equation}
\psi_{\mathrm{in}}(x)
\sim
(x_h-x)^{-i\widehat\omega/q_h}.
\label{eq:brane-infalling}
\end{equation}
Unlike regularity at the soliton tip, this is an
absorbing condition. The infalling condition together with the AdS boundary
data determines the black-brane retarded Green's
function whose analytic continuation admits complex
quasinormal poles \cite{Kovtun:2005ev}. The subsequent spectral density is
continuous on the real-frequency axis. The conserved Wronskian current yields the continuous spectral density as\begin{equation}
\rho(\widehat\omega)
=
\frac{\pi}{8}\widehat\omega^4
\left[
1-\frac{12}{\widehat\omega^2}
+O(\widehat\omega^{-3})
\right].
\label{eq:flux}
\end{equation}
The continuum is robust in any regular absorbing horizon with infalling boundary conditions. Since the Wightman measure is \begin{equation}
G_{12}(\omega)
=
\frac{\rho_{\mathrm{spec}}(\omega)}
{\sinh(\beta\omega/2)},
\label{eq:KMS}
\end{equation}
in the Lanczos implementation, this is discretized on a grid with proper weights. One needs to extend this grid to large $\omega$ to capture the right asymptotics.

\section{Results}
\label{sec4}
In this section, we demonstrate our primary results that contain the individual growth of Krylov complexity captured by the discrete and continuous spectral measures of the AACtype hairy soliton and hairy black brane saddles. We also observe the change in the Krylov growth at $\beta=L_{\theta}$ where the exchange of saddles occurs. 
\subsection{Krylov complexity for hairy soliton and black hole}
 Convergence of the Krylov 
results for soliton is assessed independently by varying the
number of included normal modes, arithmetic precision,
and Krylov-chain dimension. The
finite-time evolution is checked for stability under
increasing spectral truncation. The structure of the confined Lanczos coefficients
can be illustrated by a measure containing two
positive frequencies $\omega_1<\omega_2$ and their
negative-frequency partners. Let the relative weights
satisfy $w_2/w_1=\varepsilon$. The corresponding
four-dimensional Krylov space has the exact
coefficients
\begin{equation}
\begin{aligned}
b_1^2
&=
\frac{\omega_1^2+\varepsilon\omega_2^2}
{1+\varepsilon},
~b_2^2
=
\frac{\varepsilon(\omega_2^2-\omega_1^2)^2}
{(1+\varepsilon)
(\omega_1^2+\varepsilon\omega_2^2)},
~b_3^2
=
\frac{(1+\varepsilon)\omega_1^2\omega_2^2}
{\omega_1^2+\varepsilon\omega_2^2},
 ~b_4=0.
\end{aligned}
\label{eq:two-level-exact}
\end{equation}
These follow from the moments of the spectral measure. 
For $\varepsilon\ll1$, these reduce to
\begin{equation}
b_1=\omega_1+O(\varepsilon),
\qquad
b_2=
\sqrt{\varepsilon}\,
\frac{\omega_2^2-\omega_1^2}{\omega_1}
+O(\varepsilon^{3/2}),
\qquad
b_3=\omega_2+O(\varepsilon).
\label{eq:two-level}
\end{equation}
The suppressed coefficient $b_2$ acts as a weak
link in the Krylov chain. At fixed time,
the dynamics approaches that of a single
frequency pair,
\begin{equation}
K(t)\longrightarrow\sin^2(\omega_1t),
\qquad \varepsilon\to0.
\label{eq:single-mode-K}
\end{equation}
\begin{figure}[htbp]
  \centering
  \includegraphics[width=0.99\textwidth]{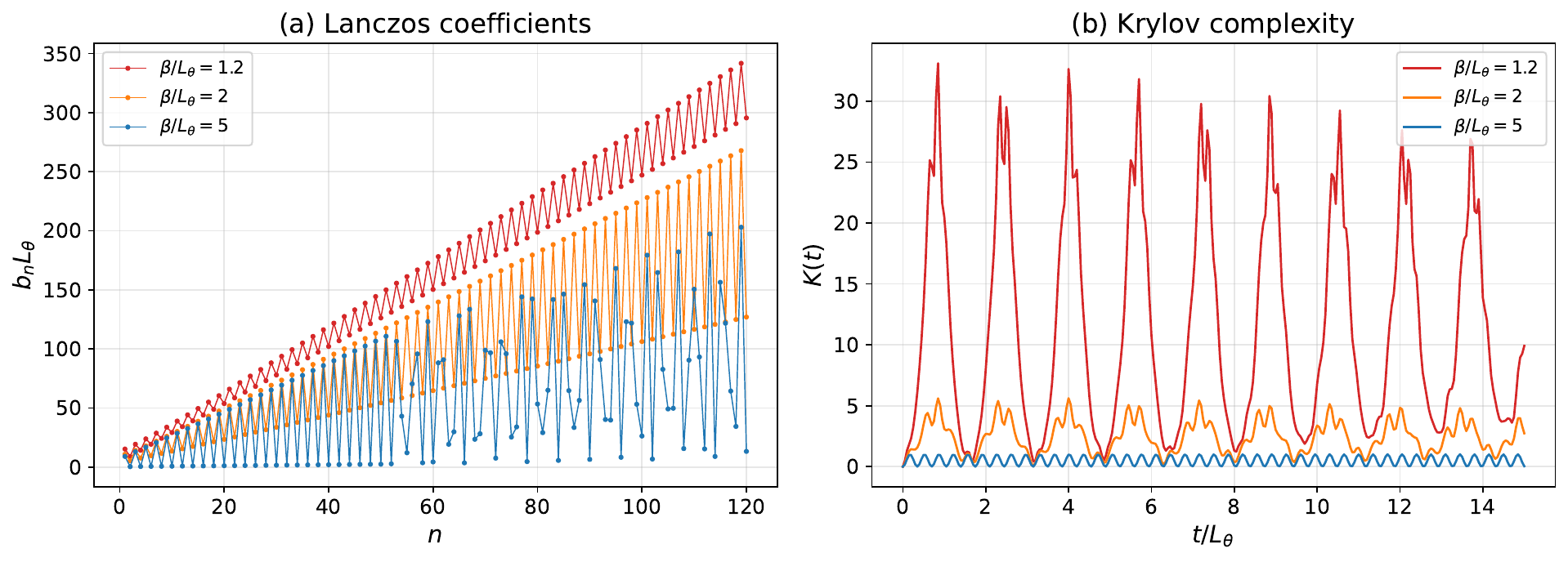}
  \caption{(a) Lanczos coefficients and (b) Krylov complexity $K(t)$ of the zero-momentum modes in the hairy AdS$_5$ soliton at $a = -0.004$, for three
  values of the inverse temperature, $\beta/L_\theta = 1.2,\,2,\,5$. Lanczos depth 400 with 222 normal modes; $K(t)$ at depths 300 and 400 agrees to $10^{-13}$ for $t\le60\,L_\theta$.}
  \label{fig:soliton_krylov}
\end{figure}Figure~\ref{fig:soliton_krylov} shows the resulting
finite-time evolution. At $\beta/L_\theta=5$,
the complexity is dominated by an approximately
single-frequency oscillation. At
$\beta/L_\theta=1.2$, additional modes
modify
the amplitude and temporal structure of the
oscillations. These features simultaneously depend  on
the frequency spacing and the relative residues.\\
\begin{figure}[h!]
\includegraphics[width=0.4\linewidth]{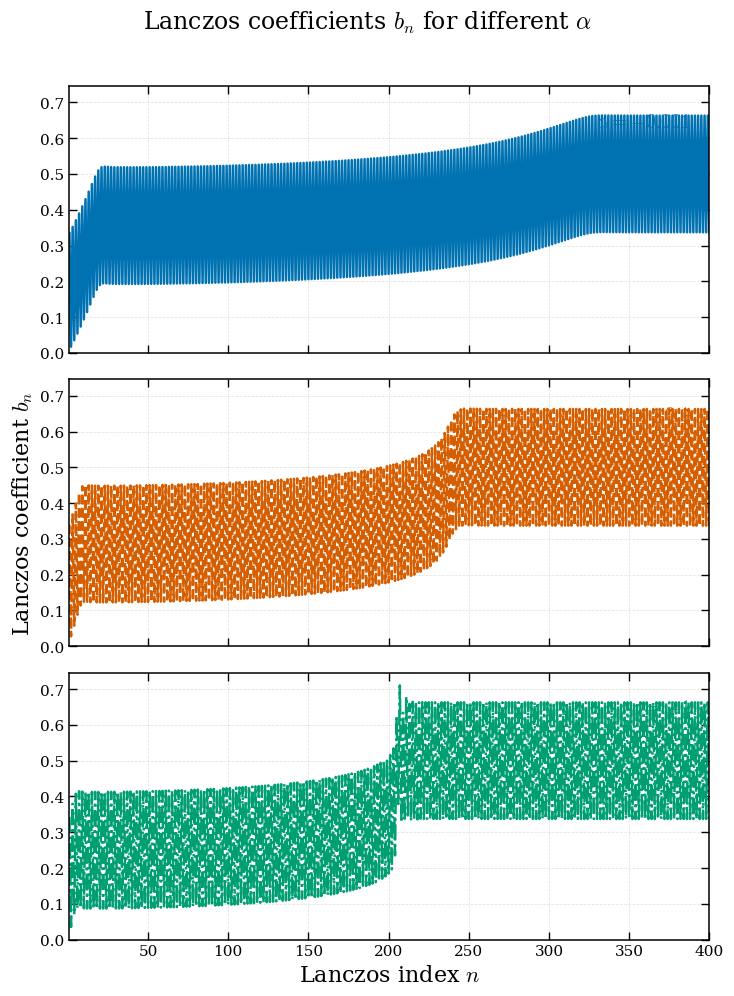}
\includegraphics[width=0.6\linewidth]{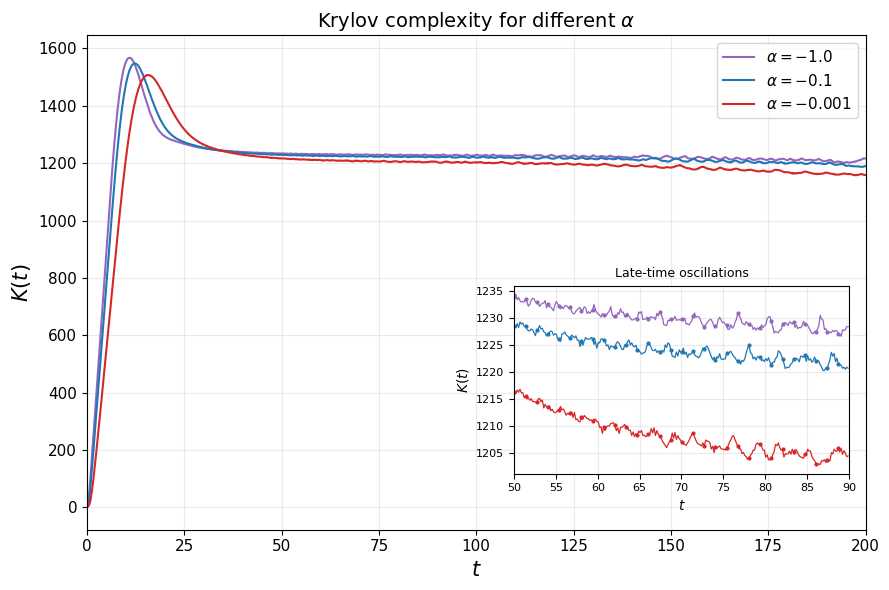}
    \caption{Lanczos coefficient $b_n$ 
    at fixed $\eta= 1.5,\,\, \alpha= -0.1,\,\, l=0.2\,\, k=400\,\,\nu=80$. The chosen $\alpha$ values are $\alpha=-0.001$ (Blue),$\alpha=-0.1$ (Orange) and $\alpha=-1$ (Emerald green). The spectrum is discretized over the range $\omega\in[120,368]$ and $N=8000$ grid points. The Krylov chain is constructed up to $\text{max\_steps}=2500$.}
    \label{fig:BH-plots}
\end{figure}
We now turn to Krylov dynamics for the 5D AAC-type hairy black brane saddle. The thermally
symmetric continuous spectral measure is proportional to $G_{12}(\omega)
=
\frac{\rho(\omega)}
{\sinh(\beta\omega/2)}$.
As $\rho(\omega)$ is odd,
$G_{12}(\omega)$ is even and nonnegative.
Its ultraviolet tail reads as
\begin{equation}
G_{12}(\omega)
\propto
|\omega|^4e^{-\beta|\omega|/2},
\qquad
\beta|\omega|\gg1.
\label{eq:brane-thermal-tail}
\end{equation}
A sufficiently regular measure with this tail is
expected to give the linear growth of Lanczos coefficients $b_n\propto \frac{n}{\beta}$. For the scenario considered here, this leading slope is
insensitive to the scalar hair, whereas the
finite-order coefficients depend on the full
spectral function.

Starting from the zeroth Krylov site,
its probability distribution is
\begin{equation}
|\phi_n(t)|^2
=
\frac{\tanh^{2n}(\alpha t)}
{\cosh^2(\alpha t)},
\label{eq:linear-chain-probability}
\end{equation}
which gives
\begin{equation}
K(t)
=
\sum_{n=0}^{\infty}
n|\phi_n(t)|^2
=
\sinh^2(\alpha t).
\label{eq:linear-chain-K}
\end{equation}
Thus an exactly linear chain grows as
$K(t)\sim e^{2\alpha t}/4$ at late times.
For $\alpha=\pi/\beta$, the corresponding
exponent is $2\pi/\beta$. The black-brane
Lanczos coefficients are not exactly linear
at finite $n$, so this result provides an
analytic benchmark rather than an exact
expression for their Krylov complexity. A practical limitation arises when
exponentially spreading Krylov amplitudes
are evolved on a finite chain. Truncation of the tridiagonal Jacobi matrix to finite $N_K$ sites imposes
the artificial bound on the Krylov complexity as
\begin{equation}
0\leq K(t)\leq N_K-1.
\label{eq:brane-finite-chain-bound}
\end{equation}
Once the wavefunction reaches the endpoint,
reflections and finite-dimensional recurrences
 produce apparent saturation, which we refer to as the
\emph{Krylov wall}.
 
\begin{figure}[t]\centering
\includegraphics[width=0.7\linewidth]{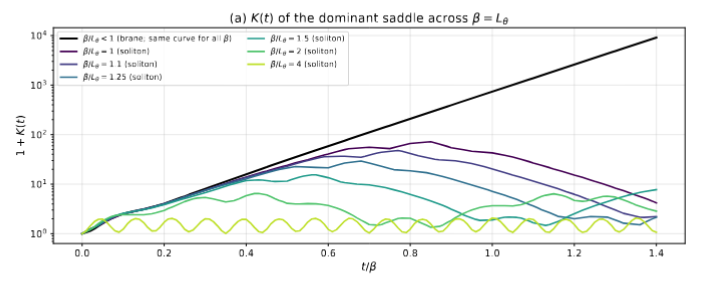}
\hfill
\includegraphics[width=0.5\linewidth]{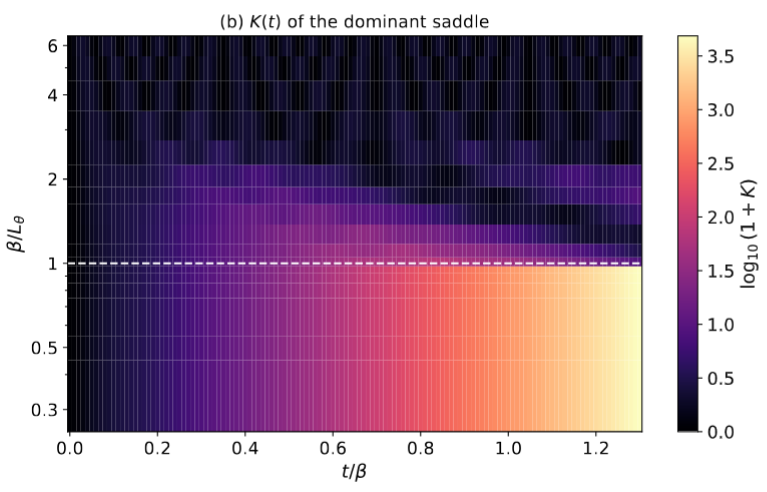}
\caption{ (a) $K(t)$ of the dominant saddle against
$t/\beta$: the brane (a single curve for all $\beta<L_\theta$,
from a chain of $64000$ sites, converged up to $t=1.4\beta$)
and the soliton at $\beta/L_\theta=1$--$4$. (b) $\log_{10}(1+K)$ in the $(t/\beta,\beta/L_\theta)$ plane: the brane below the dashed line (from a chain of $64000$ sites, converged up to $t=1.3\beta$) and the soliton above it. For $t\lesssim0.3\beta$ the two saddles are not distinguished only from absolute values of Complexity..}
\label{fig:differentK(t)}
\end{figure}
\begin{figure}[t]
\includegraphics[width=0.5\linewidth]{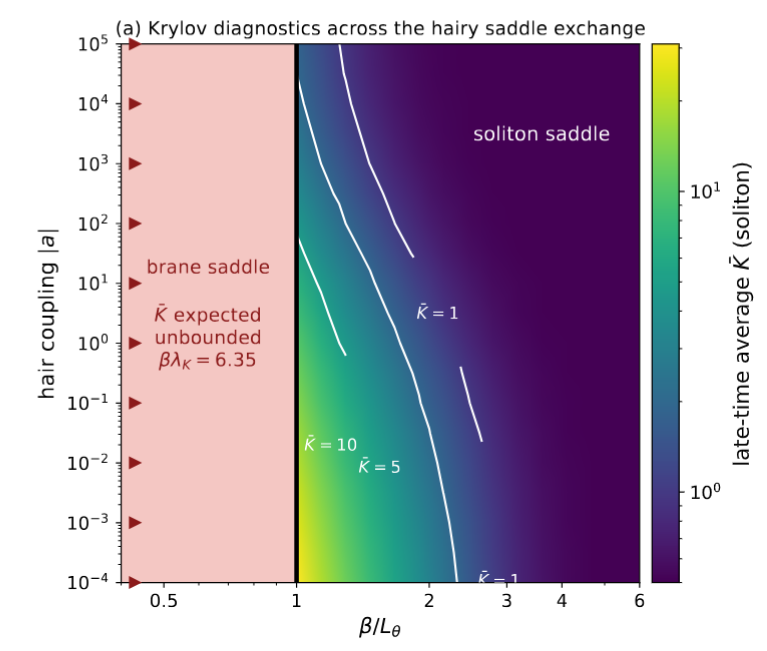}
\hfill
\includegraphics[width=0.5\linewidth]{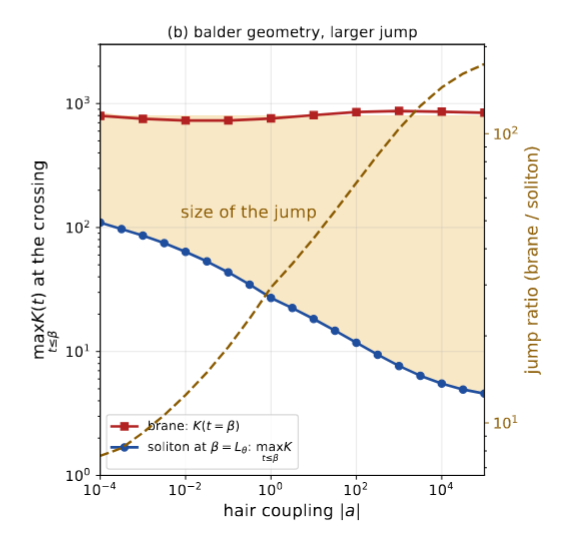}
\caption{Krylov diagnostics across the hairy saddle exchange. The line $\beta=L_\theta$ represents the free-energy crossing of the hairy pair. The plotted quantities come from finite-time and finite-depth calculations. (a) Soliton side (with contours):
late-time average $\overline K$ over the resolved window for 19 chosen $a$ values and 15
temperatures (certified to $0.3\%$). Brane side (shaded): $\overline K$ is unbounded, computed for the $a$ values
marked by triangles. (b) Size of the jump at $\beta=L_\theta$
against the hair coupling, and the ratio of the two sides
(right axis).}
\label{fig:across}
\end{figure}
\subsection{Soliton/black brane saddle exchange }
To initiate the probing of the soliton/black brane saddle exchange via Krylov complexity, we compare $K(t)$ itself on the two sides
of the crossing in Fig.~\ref{fig:differentK(t)}. At early times the
two saddles cannot be distinguished as, by
\eqref{eq:early-K}, every Krylov complexity begins as
$K\simeq b_1^2t^2$, and $b_1^2$ is nearly the same on the two sides. Furthermore, short times probe only a few low
moments of the spectral measure, and hence do not
discriminate between a discrete comb and a continuum. 
However, the difference emerges once the discreteness of the soliton
spectrum disappears. The brane complexity continues to grow
approximately as $e^{2\pi t/\beta}$, whereas the soliton
complexity turns over after a certain time for each $t$. Eventually, near the crossing $\beta=L_{\theta}$ it peaks around
$t\simeq0.75\beta$, and at $\beta=2L_\theta$ it turns over
already near $t\simeq0.3\beta$. The ratio of brane to
soliton complexity increases with time. It implies that the
quantities distinguishing the saddles are therefore
late-time quantities. 

The location of the exchange as well as the jump of the exponent are whatsoever independent of the hair parameter
$a$. Nevertheless, the size of the jump from $\overline{K}$ of black brane to that of soliton increases monotonically with the increase in the hair parameter $|a|$. 
The asymptotic spacing between $\overline{K}$ of hairy soliton and hairy black brane at the crossing increases  from $3.83$ at $|a|=10^{-5}$ through $4.06$ at $|a|=10^{-3}$ and $5.84$ at $|a|=10^{2}$, to $7.525$ at $|a|=10^{8}$. A larger spacing
signifies fewer appreciably populated modes at the crossing, a
more concentrated measure. Such understanding eventually leads to smaller confined
complexity. 
The complete picture is collected in
Fig.~\ref{fig:across}. The figure
displays the saddle-resolved dynamical diagnostic: the line $\beta=L_\theta$ separating the
two regimes is the free-energy crossing.

\section{Summary and outlook}
\label{sec5}
We have investigated the Krylov dynamics in five-dimensional Einstein--scalar theories
admitting exact AAC family of hairy black-brane and AdS-soliton
solutions. 
The qualitatively different discrete and continuous structures of the corresponding
spectral measures evolve from the regularity of the soliton geometry at the smooth cap and the infalling horizon condition
of the black brane obtainable directly
from a conserved radial flux.
These spectral differences lead to oscillatory Krylov dynamics for soliton with structured Lanczos coefficients, 
while the continuous black-brane measure  exhibits
asymptotically linear Lanczos coefficients and exponential growth of numerically resolved Krylov complexity.

Our outcome of oscillatory and exponential Krylov growth can distinguish the point of the saddle exchange at $\beta=L_{\theta}$. Further, the dependence on scalar hair in the theory manifests as a deciding factor in the size of the saddle crossing, as seen by Krylov complexity.
Throughout our study, we ensure controlled Krylov truncation numerically on both sides.

 We leave our present work with several intriguing questions to solve. The most immediate one is to incorporate the true
scalar glueball channel of the hair. This requires the
gauge-invariant treatment of the coupled scalar--metric system.
Other members of the AAC family along with numerically established hairy soliton solutions may also enhance our insights. Finally, in the no-hair limit, the saddle exchange acquires the description of the genuine  confinement--deconfinement thermodynamic transition. It would be interesting to quantify this phenomenon on the spectral resolution via Krylov complexity in suitable confining geometries.


\section*{Acknowledgements}
AC would like to thank the Research project supported
by the program “Excellence initiative – research university” for the AGH University under the
project IDUB 501.696.7996 for providing funds to carry out substantial part of this work. SP gratefully acknowledges DIT University, Dehradun, for providing the necessary institutional support, and academic environment. ABan was supported in part by an OPERA grant from BITS-Pilani, and further an early career research grant ANRF/ECRG/2024/002604/PMS from ANRF India. He also acknowledges financial support from the Asia Pacific Center for Theoretical Physics (APCTP) via an Associate Fellowship.

\bibliographystyle{QCDEX2026}
\bibliography{QCDEX2026}

\end{document}